\documentclass[reprint,
nofootinbib,
 amsmath,amssymb,
 aps,
 prd,
floatfix,
]{revtex4-2}

\usepackage{bm}
\usepackage{graphicx}
\usepackage{hyperref}
\usepackage{mathtools}

\newcommand{\MAGIC}{MAGIC}

\newcommand{\MAGICl}[1]{MAGIC$_{#1}$}

\makeatletter

\renewcommand*{\p@subsection}{}

\renewcommand*{\p@subsubsection}{}
\makeatother
\numberwithin{equation}{section}

\newcommand{\fm}{\mathfrak{m}}
\newcommand{\sqg}{\sqrt{-g}}
\newcommand{\Cc}{\mathcal{C}}
\newcommand{\Jf}{\mathfrak{J}}
\newcommand{\Ff}{\mathfrak{F}}
\newcommand{\om}{\boldsymbol{\omega}_{\mathfrak{m}}}

\newcommand{\eff}{_{\rm eff}}
\newcommand{\dd}{\mathrm{d}}

\newcommand{\gnabla}{\mathrlap{\overset{\mathclap{(g)}}{\phantom{\nabla}}}\nabla}

\newcommand{\gBox}{\mathrlap{\overset{\mathclap{(g)}}{\phantom{\Box}}}\Box}

\newcommand{\TDiff}{\mathrm{TDiff}_{\fm}}
\newcommand{\Lie}{\pounds}

\begin{document}

\title{Metric-affine gravity with dynamical chronology protection and no gradient instabilities}

\author{Moustafa Ismail}
\email{MoustafaKamel.Ismail@unh.edu}
\author{David Mattingly}
\email{David.Mattingly@unh.edu}
\affiliation{University of New Hampshire, Durham, New Hampshire 03824, USA}

\date{\today}
\begin{abstract}
In previous work, we introduced metric-affine gravity imposing chronology (MAGIC), a model that realizes chronology protection in the infrared by turning a projective mode of metric-affine gravity into a time function. In the original model, however, fluctuations of this time function suffer from a gradient instability. Here, we trace this instability back to an arbitrary choice in the construction. In particular, the constraint that renders the projective mode timelike depends on the ratio of a background four-volume $\sqrt{\fm}$ to the metric volume $\sqg$, raised to a power $\ell$, that is, $(\sqrt{\fm}/\sqg)^\ell$. The original model sets $\ell=4$, but the geometric construction works equally well for any $\ell>0$. On shell, the chronology-protecting sector is effectively a barotropic fluid whose equation-of-state parameter $w\eff$ and sound speed $c_s$ are related by $c_s^2 = w\eff =\ell/(2-\ell)$, so $\ell=4$ gives $c_s^2=-2$ and hence the gradient instability. When matter does not couple to $\fm$, this fluid is free of ghosts and gradient instabilities only for $0<\ell<2$. Requiring fluctuations of the time function to propagate on the light cone, $c_s^2=1$, singles out $\ell=1$. Everything that made the original MAGIC protect chronology survives this modification, and the resulting theory is also stable.
\end{abstract}

\maketitle

\section{Introduction}
\label{sec:intro}
General relativity (GR) admits spacetimes with closed timelike curves. The G\"odel universe~\cite{Godel1949}, the spacetimes of rotating cylinders and moving cosmic strings~\cite{Tipler1974,Gott1991}, traversable wormholes~\cite{MTY1988}, and the maximally extended Kerr geometry~\cite{Carter1968} are all examples. In such cases, the standard initial-value problem is ill-defined~\cite{Friedman1990}. In 1992, Hawking proposed the chronology protection conjecture~\cite{Hawking1992}, asserting that the laws of physics do not allow closed timelike curves to appear. Semiclassical arguments further suggested that such protection comes from the ultraviolet regime~\cite{Hawking1992,KRW1997}. If this is the case, then any low-energy remnant must appear as a departure from GR, as GR itself does not forbid time machines.

In previous work~\cite{MAGIC}, we proposed a toy model, metric-affine gravity imposing chronology (\MAGIC{}), that examined the possibility of an infrared remnant of a quantum gravity chronology protection mechanism within the geometric structures of GR rather than in an additional field. The idea was to utilize the projective freedom of metric-affine gravity. When the metric and the connection are varied independently, the Einstein--Hilbert action determines the connection only up to a projective shift~\cite{Hehl1995,SotiriouLiberati2007,DadhichPons2012,Bernal2017}. In \MAGIC{}, we broke this projective symmetry with a constraint---built from the metric determinant $g$ and a fixed background density $\fm$---that renders the trace of the non-metricity, $Q_\mu$, timelike. A second constraint, on the homothetic curvature, makes $Q_\mu$ closed, so that together the two constraints turn the projective mode into the gradient of a time function, $Q_\mu = 2\partial_\mu \phi$. When this time function $\phi$ is globally defined, the spacetime is stably causal~\cite{Hawking1969,HawkingEllis,Minguzzi2019}, thereby precluding closed timelike curves.

In its original form, however, \MAGIC{} suffers from a gradient instability. In particular, on a spatially flat Friedmann--Lema\^itre--Robertson--Walker (FLRW) background, the sound speed $c_s$ of its only propagating scalar satisfies $c_s^2=-2$, so short-wavelength fluctuations of the time function grow exponentially. We arrived at this conclusion by noting that, locally and in a suitable gauge, \MAGIC{} belongs to the class of generalized unimodular gravity (GUMG) theories~\cite{BK2017,BKKN2019,BKV2021}, whose cosmological perturbations have been studied in detail.

In this paper, we show that this gradient instability can be removed without changing the underlying chronology protection. The constraint that renders $Q_\mu$ timelike contains the ratio $\sqrt m \equiv \sqrt\fm/\sqg$ raised to a power $\ell$, which the original model arbitrarily set to $\ell=4$. Yet the geometric construction works for \emph{any} positive power $\ell$. We therefore generalize it to a one-parameter family, \MAGICl{\ell}. On shell, the chronology sector behaves as a barotropic fluid whose equation-of-state parameter satisfies $w\eff=c_s^2=\ell/(2-\ell)$. For $0<\ell<2$ and a positive energy density, the fluid has neither ghosts nor gradient instabilities---this remains true even when matter couples weakly to the background. Demanding, moreover, that fluctuations of the time function propagate on the light cone singles out $\ell=1$. We also strengthen the argument for metric non-degeneracy by showing that, on the non-trivial branch (that is, when the theory is not simply GR), a degeneracy at fixed background density corresponds to a curvature singularity, and so does any caustic of the flow of the time function.

The paper is organized as follows. In Sec.~\ref{sec:review}, we review the necessary parts of \MAGIC{}. In Sec.~\ref{sec:anatomy}, we trace the instability back to the violation of the null energy condition by the chronology sector. In Sec.~\ref{sec:fix}, we introduce the \MAGICl{\ell} family, derive the window of stability, and show that degenerate metrics remain suppressed. In Sec.~\ref{sec:ell1}, we single out $\ell=1$ and compare it with the original model, and we conclude in Sec.~\ref{sec:conclusion}.

\subsection*{Notation and conventions}

We use the signature $(-,+,+,+)$ and units with $8\pi G=c=1$. Greek indices run over spacetime and Latin indices over space, $g$ is the determinant of $g_{\mu\nu}$, and boldface symbols, such as $\mathbf g$ and $\boldsymbol\Gamma$, denote the fields as a whole. The covariant derivative $\nabla$ refers to the independent connection $\Gamma^\rho{}_{\mu\nu}$, with $\nabla_\mu V^\rho\equiv\partial_\mu V^\rho+\Gamma^\rho{}_{\mu\nu}V^\nu$, and its Riemann tensor is
\begin{align}
    R^\rho{}_{\sigma\mu\nu}[\boldsymbol\Gamma] \equiv\partial_\mu\Gamma^\rho{}_{\nu\sigma}-\partial_\nu\Gamma^\rho{}_{\mu\sigma}+\Gamma^\rho{}_{\mu\kappa}\Gamma^\kappa{}_{\nu\sigma}-\Gamma^\rho{}_{\nu\kappa}\Gamma^\kappa{}_{\mu\sigma},
\end{align}
with $R_{\sigma\nu}[\boldsymbol\Gamma] \equiv R^\rho{}_{\sigma\rho\nu}[\boldsymbol\Gamma]$ and $R[\mathbf g,\boldsymbol\Gamma] \equiv g^{\mu\nu} R_{\mu\nu}[\boldsymbol\Gamma]$. For the Levi-Civita connection, we write $\{g\}^\rho{}_{\mu\nu}$ and $\gnabla$ for its Christoffel symbols and covariant derivative. A scalar density $\mathfrak S$ of weight $n$ picks up the $n$th power of the Jacobian $|\partial x/\partial x'|$ under $x\to x'$, so $\sqg$ has weight one. The covariant derivative of $\mathfrak S$ is
\begin{align}\label{covDer}
\nabla_\mu\mathfrak S\equiv\partial_\mu\mathfrak S-n\,\Gamma^\nu{}_{\mu\nu}\mathfrak S.
\end{align}
Finally, we define the shorthand $(\partial\phi)^2\equiv g^{\mu\nu}\partial_\mu\phi\,\partial_\nu\phi$.

\section{MAGIC: A brief review}
\label{sec:review}

In this section, we review only the parts of \MAGIC{} that we use later in the paper, referring the reader to Ref.~\cite{MAGIC} for more details.

\subsection{The action and the constraints}
\label{sec:review-constraint}

When the metric and the connection are varied independently, the Einstein--Hilbert action determines the connection only up to a projective transformation,
\begin{align}
\Gamma^\rho{}_{\mu\nu}=\{g\}^\rho{}_{\mu\nu}+\delta^\rho_\nu A_\mu,
\label{eq:projective}
\end{align}
where the one-form $A_\mu$ is pure gauge~\cite{DadhichPons2012,Bernal2017}. In \MAGIC{}, we turn part of this gauge freedom into a physical degree of freedom. The projective mode enters the construction through two geometric objects. The first is the non-metricity tensor $Q_{\rho\mu\nu} \equiv \nabla_\rho g_{\mu\nu}$, through its trace
\begin{align}
Q_\rho&\equiv g^{\mu\nu}Q_{\rho\mu\nu}=2\,\frac{\nabla_\rho\sqg}{\sqg}.
\label{eq:Qtrace}
\end{align}
The second is the homothetic curvature of the independent connection,
\begin{align}
    R'_{\mu\nu} \equiv R^\rho{}_{\rho\mu\nu}[\boldsymbol\Gamma] =2\,\partial_{[\mu}\Gamma^\rho{}_{\nu]\rho}.
\end{align}
Both objects are sensitive to $A_\mu$.

To build the constraints, we introduce a fixed background scalar density $\fm$ of weight two, the same weight as $g$. It defines a smooth and positive volume form, whose ratio to the metric volume form is a proper scalar,
\begin{align}
    \om \equiv \sqrt\fm\,\dd^4x,\qquad \sqrt m\equiv\frac{\sqrt\fm}{\sqg}.
\label{eq:omega}
\end{align}
This permits a meaningful, coordinate-independent definition of degeneracy, since a collapse of the metric volume at fixed $\om$ is equivalent to $m\to\infty$. With these ingredients, the original \MAGIC{} action reads
\begin{align}
S_{\rm MAGIC_4} &=\frac{1}{2}\int \dd^4x\,\sqg\,\big(R[\mathbf g,\boldsymbol\Gamma]-2\Lambda\big)+S_{\rm m}[\mathbf g,\Psi;\fm]\notag\\
&+\frac{1}{2} \int \dd^4 x \, \sqg\, \lambda \,\mathcal{C}_4 +\frac{1}{2}\int \dd^4x\,\sqg\,\xi^{[\mu\nu]}R'_{\mu\nu},
\label{eq:SMAGIC4}
\end{align}
where $\Lambda$ is the cosmological constant, $S_{\rm m}$ is the action of the matter fields $\Psi$, the fields $\lambda$ and $\xi^{[\mu\nu]}$ are Lagrange multipliers, and
\begin{align}\label{eq:family4}
    \mathcal{C}_4 = \frac{1}{4} g^{\mu\nu} Q_\mu Q_\nu + m^2.
\end{align}
We refer to the last two terms of Eq.~\eqref{eq:SMAGIC4}, together with the projective mode that they constrain, as the chronology sector.

We allow the matter action to depend on $\fm$ as well for the following reason. The very existence of the fixed density $\fm$ breaks the active diffeomorphisms of the gravitational sector down to a subset thereof that preserves $\om$. This subset is generated by vector fields $\zeta^\mu$ that leave $\fm$ invariant,
\begin{align}
\Lie_\zeta\fm=2\sqrt\fm\;\partial_\mu\big(\sqrt\fm\,\zeta^\mu\big)=0,
\label{eq:TDiff}
\end{align}
where $\Lie_\zeta$ is the Lie derivative along $\zeta^\mu$; these diffeomorphisms form the group $\TDiff$ of transverse diffeomorphisms, familiar from unimodular gravity~\cite{HenneauxTeitelboim1989} and from field theories with broken diffeomorphisms~\cite{JMM2024a}. If $\fm$ is the infrared remnant of whatever ultraviolet physics protects chronology, integrating that physics out has no reason to spare the matter sector, so $\TDiff$ is a natural symmetry of the whole theory of both gravity and matter. We assume this throughout. Matter that does not couple to $\fm$, which we call $\fm$-blind, is the special case that preserves the full diffeomorphism group.

Varying the action with respect to $\lambda$ gives the norm condition $\mathcal{C}_4 =0$, or
\begin{align}
g^{\mu\nu}Q_\mu Q_\nu=-4m^2 ,
\label{eq:normMAGIC}
\end{align}
which forces $Q_\mu$ to be timelike. It also excludes the Levi-Civita connection, since $Q_\mu=0$ would require $m=0$, whereas $m>0$ by construction. Varying the action with respect to $\xi^{[\mu\nu]}$ gives $R'_{\mu\nu}=0$. By Eqs.~\eqref{covDer} and~\eqref{eq:Qtrace}, the homothetic curvature is $R'_{\mu\nu}=-\partial_{[\mu}Q_{\nu]}$, so this closure constraint is equivalent to $\partial_{[\mu}Q_{\nu]}=0$. On a contractible patch, $Q_\mu$ is then the gradient of a scalar, which we write as $Q_\mu=2\partial_\mu\phi$, and Eq.~\eqref{eq:normMAGIC} becomes
\begin{align}
(\partial\phi)^2=-m^2 .
\label{eq:phinormMAGIC}
\end{align}
The scalar $\phi$ is therefore a local time function. If, moreover, $Q_\mu$ is exact on the whole manifold, $\phi$ is a global time function, and the spacetime is stably causal~\cite{Hawking1969,HawkingEllis,Minguzzi2019}.

\subsection{Field equations}
\label{sec:review-field}

Varying the action with respect to the connection gives an equation that splits into two parts, the Palatini equation of GR and a Gauss law,
\begin{align}
\partial_\nu\Ff^{\mu\nu}=\Jf^\mu,
\label{eq:Gauss}
\end{align}
where $\Ff^{\mu\nu} \equiv \sqg\,\xi^{[\mu\nu]}$ and $\Jf^\mu \equiv\frac{1}{2}\lambda\sqg\,Q^\mu$. The Gauss law comes from the projective part of the connection variation, $\delta\Gamma^\rho{}_{\mu\nu}=\delta^\rho_\nu\,\delta A_\mu$, under which the Einstein--Hilbert term is invariant, so that only the $\lambda$ term, through $Q_\mu$, and the $\xi$ term, through $R'_{\mu\nu}$, contribute~\cite{MAGIC}. Here, $\Ff^{\mu\nu}$ plays the role of an antisymmetric, Maxwell-like field strength, and $\Jf^\mu$ is a conserved current, $\partial_\mu\Jf^\mu=0$. The Palatini equation, on the other hand, determines the connection up to the projective shift of Eq.~\eqref{eq:projective}. With $Q_\mu=2\partial_\mu\phi$, the shift is $A_\mu=-\frac{1}{4}\partial_\mu\phi$, and the independent connection is
\begin{align}
\Gamma^\rho{}_{\mu\nu}=\{g\}^\rho{}_{\mu\nu}-\frac14\,\delta^\rho_\nu\,\partial_\mu\phi .
\label{eq:Gammasol}
\end{align}
Current conservation then becomes the equation of motion of the time function,
\begin{align}
\frac{1}{\sqg}\,\partial_\mu\big(\lambda\sqg\,g^{\mu\nu}\partial_\nu\phi\big)=0 .
\label{eq:phiEOM}
\end{align}

Finally, varying the action with respect to the metric gives the Einstein equations with a correction $\Cc_{\mu\nu}$ from the chronology sector,
\begin{align}
&G_{\mu\nu}+\Lambda g_{\mu\nu}+\Cc_{\mu\nu} = T_{\mu\nu},\notag\\
&\Cc_{\mu\nu} \equiv \lambda\,\partial_\mu\phi\,\partial_\nu\phi+2\lambda m^2 g_{\mu\nu},
\label{eq:EinsteinMAGIC}
\end{align}
where $G_{\mu\nu}$ is the Einstein tensor of the Levi-Civita connection, and the matter stress tensor is
\begin{align}
T_{\mu\nu}\equiv-\frac{2}{\sqg}\,\frac{\delta S_{\rm m}}{\delta g^{\mu\nu}}.
\label{eq:Tdef}
\end{align}
With the unit normal to the constant-$\phi$ slices defined by $u_\mu\equiv-\partial_\mu\phi/m$, the chronology correction can be written formally as a perfect fluid,
\begin{align}\label{2.15}
    T^{\rm eff}_{\mu\nu} \equiv -\Cc_{\mu\nu} = \left(\varepsilon\eff +p\eff\right) u_\mu u_\nu +p\eff g_{\mu\nu},
\end{align}
with energy density and pressure
\begin{align}
\varepsilon\eff = \lambda m^2,\qquad p\eff = -2\lambda m^2.
\label{eq:fluidMAGIC}
\end{align}
Hence, it obeys an equation of state, $p\eff = w\eff \varepsilon\eff$, with $w\eff=-2$. If the fluid has a positive energy density, then $\lambda>0$, and $\varepsilon\eff+p\eff=-\lambda m^2<0$. It thus violates the null energy condition, and, as we shall see in Sec.~\ref{sec:anatomy}, this is the origin of the gradient instability.

\subsection{Cosmology and the scalar mode}
\label{sec:review-cosmo}

The gradient instability found in Ref.~\cite{MAGIC}, on the matter-free, spatially flat FLRW branch of the model with $\Lambda=0$ and a positive energy density in the chronology sector, arises as follows. First, the spatial slices are non-compact. Indeed, on a compact slice, integrating the time component of Eq.~\eqref{eq:Gauss}, $\partial_i\Ff^{ti}=\Jf^t$, over the slice would force the total projective charge, $\int\dd^3x\,\Jf^t$, to vanish, and on a homogeneous background this would set $\lambda$, and with it the energy density of the chronology sector, to zero. To isolate the scalar mode, unitary gauge with $\phi=t$ is most convenient. With $N$ the lapse and $h$ the determinant of the spatial metric, $g^{tt}=-1/N^2$ and $-g=N^2h$, so the norm condition, Eq.~\eqref{eq:phinormMAGIC}, reads $N=\fm/h$. In spatial coordinates in which $\fm=1$, this is a lapse constraint of the GUMG type, $N=f(h)$ with $f$ a given function~\cite{BK2017,BKKN2019,BKV2021}, and the perturbation theory of GUMG gives, besides the two tensor modes of GR, a single scalar mode with the quadratic action
\begin{align}
S^{(2)} = \frac12\int \dd\eta\,\dd^3x\,\mathcal{Z}^2\left[\chi'^2-c_s^2\,(\partial_i\chi)^2\right].
\label{eq:S2MAGIC}
\end{align}
Here, $\eta$ is conformal time, a prime denotes $\dd/\dd\eta$, and $\chi$ is the curvature perturbation of the constant-$\phi$ slices, which enters the perturbed spatial metric as
\begin{align}
\delta h_{ij}=a^2\left(-2\chi\,\delta_{ij}+2\,\partial_i\partial_jE\right),
\end{align}
with $a(\eta)$ the scale factor and $E$ the other scalar perturbation of the spatial metric. For \MAGIC{},
\begin{align}
\mathcal{Z}^2=\frac32\,a^2,\qquad c_s^2=-2.
\label{eq:Z2MAGIC}
\end{align}
The scalar has positive kinetic energy but negative gradient energy, so its short-wavelength modes grow exponentially. This gradient instability is what we set out to remove. In Sec.~\ref{sec:stability}, we rederive both coefficients of Eq.~\eqref{eq:Z2MAGIC} independently, for general $\ell$.

\section{The source of the instability}
\label{sec:anatomy}

The connection between violating the null energy condition and the gradient instability is more transparent in the language of fluids, whose use is legitimate here for two reasons. First, in the absence of matter,\footnote{We return to matter, which generally exchanges energy and momentum with the chronology sector through $\fm$, in Sec.~\ref{sec:constant}.} which is the setting of Sec.~\ref{sec:review-cosmo}, $T^{\rm eff}_{\mu\nu}$ is conserved on shell. Taking the divergence of Eq.~\eqref{eq:EinsteinMAGIC} and using the contracted Bianchi identity, we obtain the conservation equation
\begin{align}
\gnabla^\mu T^{\rm eff}_{\mu\nu}=0 .
\label{eq:Teffcons}
\end{align}
Second, the equation of state following from Eq.~\eqref{eq:fluidMAGIC} holds identically, not only on a background. The effective fluid is therefore barotropic, and any perturbation obeys $\delta p\eff=-2\,\delta\varepsilon\eff$.

Consider, then, a barotropic perfect fluid with energy density $\varepsilon$ and pressure $p$, in a region much smaller than the scale on which the background varies, such as the Hubble radius, so that the background gradients and the self-gravity of the perturbation can be neglected. In local inertial coordinates in which the background fluid is at rest, a small perturbation changes the energy density by $\delta\varepsilon$, the pressure by $\delta p$, and the velocity by $\delta u^i$. To linear order, Eq.~\eqref{eq:Teffcons} gives
\begin{align}
\partial_t\delta\varepsilon &=-(\varepsilon+p)\,\partial_i\delta u^i,\label{eq:linfluid1}\\ (\varepsilon+p)\,\partial_t\delta u_i&=-\partial_i\delta p ,
\label{eq:linfluid2}
\end{align}
with $\delta p=c_s^2\,\delta\varepsilon$, where $c_s^2 \equiv \dd p/\dd \varepsilon$. A fluid with an equation of state $p = w \varepsilon$, with constant $w$, therefore has
\begin{align}\label{sound_speed}
    c_s^2 = w.
\end{align}
Eliminating the velocity from Eqs.~\eqref{eq:linfluid1} and~\eqref{eq:linfluid2} gives the wave equation
\begin{align}
\partial_t^2\,\delta\varepsilon=c_s^2\,\partial_i\partial^i\delta\varepsilon.
\label{eq:wave}
\end{align}
For $c_s^2>0$, the quantity $c_s$ is the speed at which the perturbation propagates, i.e., the sound speed. Equations~\eqref{eq:linfluid1} and~\eqref{eq:linfluid2} also conserve the energy of the perturbation, whose density is
\begin{align}
\mathcal E\equiv\frac{1}{2}(\varepsilon+p)\,\delta u_i\,\delta u^i+\frac{c_s^2}{2(\varepsilon+p)}\,(\delta\varepsilon)^2 .
\label{eq:waveenergy}
\end{align}
The first term is the kinetic energy of the flow, with the quantity $\varepsilon+p$ playing the role of the inertial mass density, and the second is the energy stored in compression. A healthy sound wave needs both terms to be positive, that is, $c_s^2>0$ and $\varepsilon+p>0$.

In field-theoretic language, $\delta\varepsilon$ is determined by the time derivative of the perturbed time function and $\delta u^i$ by its spatial gradient. Thus, the dictionary is such that what is kinetic energy for the fluid is gradient energy for the field, and what is compression energy for the fluid is kinetic energy for the field. The sign of the compression energy is the sign of $c_s^2/(\varepsilon+p)$, and when it is negative, the scalar is a ghost. The sign of the kinetic energy of the flow, on the other hand, is the sign of $\varepsilon+p$ alone. A negative kinetic energy of the flow together with a positive compression energy is a gradient instability, for which Eq.~\eqref{eq:wave} makes short wavelengths grow exponentially.

For \MAGIC{} on the positive-energy-density branch, we have $\varepsilon\eff +p\eff <0$ and $c_s^2 =-2$. The ratio $c_s^2/(\varepsilon\eff+p\eff)$ is then positive, so the mode is \emph{not} a ghost. The kinetic energy of the flow, however, is negative while the compression energy is positive, so the mode suffers from a gradient instability. This is the same conclusion that the GUMG correspondence gives in Eq.~\eqref{eq:Z2MAGIC}. To cure this instability, we need both $c_s^2>0$ and $\varepsilon\eff +p\eff>0$.

\section{A minimal fix}
\label{sec:fix}

Having diagnosed the problem, we now turn to its solution. We note that the geometric construction of \MAGIC{} does not depend on the power of $m$ in the norm condition, Eq.~\eqref{eq:family4}. The breaking of projective invariance, the closure constraint, the identification of $Q_\mu$ with a gradient, the suppression of degenerate metrics, and the residual symmetry $\TDiff$ are all maintained for any positive power. What does depend on the power is the equation of state of the chronology sector, and with it the signs of $\varepsilon\eff+p\eff$ and of $c_s^2$, which are what we need to change.

\subsection{The generalized action}

The original action belongs to the \MAGICl{\ell} family,
\begin{align}
S_{\rm MAGIC_\ell} &=\frac{1}{2}\int \dd^4x\,\sqg\,\big(R[\mathbf g,\boldsymbol\Gamma]-2\Lambda\big)+S_{\rm m}[\mathbf g,\Psi;\fm]\notag\\
&+\frac{1}{2} \int \dd^4 x \, \sqg\, \lambda \,\mathcal{C}_\ell +\frac{1}{2}\int \dd^4x\,\sqg\,\xi^{[\mu\nu]}R'_{\mu\nu},
\label{eq:SMAGIC}
\end{align}
with
\begin{align}\label{eq:family_Q}
    \mathcal{C}_\ell \equiv \frac{1}{4} g^{\mu\nu} Q_\mu Q_\nu + m^{\ell/2}.
\end{align}
More explicitly, in terms of the fundamental ingredients,
\begin{align}\label{eq:family}
    \mathcal{C}_\ell \equiv g^{\mu\nu} \left(\frac{\nabla_\mu \sqg}{\sqg}\right) \left(\frac{\nabla_\nu \sqg}{\sqg}\right) + \left(\frac{\sqrt{\fm}}{\sqg}\right)^\ell.
\end{align}
Thus, the original construction, Eq.~\eqref{eq:SMAGIC4}, has $\ell=4$. We leave $\ell$ unspecified for now, to be restricted later by the absence of ghosts and gradient instabilities.

\subsection{Field equations}

The variations with respect to $\xi^{[\mu\nu]}$ and $\Gamma^\rho{}_{\mu\nu}$ are exactly as before, since the new term $m^{\ell/2}$ does not involve the connection. We therefore still have Eq.~\eqref{eq:Gammasol} for the connection and Eq.~\eqref{eq:phiEOM} for the time function. The variation with respect to $\lambda$ gives $\mathcal{C}_\ell =0$, which modifies Eq.~\eqref{eq:phinormMAGIC} to
\begin{align}
(\partial\phi)^2=-m^{\ell/2} .
\label{eq:phinormMAGIC_ell}
\end{align}
Next, when we vary the action with respect to the metric at fixed connection, the only new ingredient is the variation of the background term,
\begin{align}
\delta m^{\ell/2} = \frac{\ell}{2}\, m^{\ell/2}\, g_{\mu\nu}\,\delta g^{\mu\nu},
\label{eq:deltam}
\end{align}
which follows from $m \equiv \fm/(-g)$ and Jacobi's formula for the variation of a determinant. The remaining steps are carried out in Appendix~\ref{app:variation}. The result is
\begin{align}
&G_{\mu\nu}+\Lambda g_{\mu\nu}+\Cc_{\mu\nu} = T_{\mu\nu},\notag\\
&\Cc_{\mu\nu} \equiv \lambda\,\partial_\mu\phi\,\partial_\nu\phi + \frac{\ell}{2}\, \lambda\, m^{\ell/2} g_{\mu\nu}.
\label{eq:EinsteinMAGICell}
\end{align}
For $\ell=4$, it consistently reduces to Eq.~\eqref{eq:EinsteinMAGIC}.

\subsection{\texorpdfstring{The \MAGICl{\ell}}{The MAGIC-l} perfect fluid}
\label{sec:fluid}

The unit normal to the constant-$\phi$ slices is now given by $u_\mu\equiv-\partial_\mu\phi/m^{\ell/4}$, which is normalized by virtue of Eq.~\eqref{eq:phinormMAGIC_ell}. The chronology correction can then again be written formally as a perfect fluid, this time with
\begin{align}
\varepsilon\eff = \left(\frac{\ell}{2}-1\right)\lambda\, m^{\ell/2},\qquad p\eff = -\frac{\ell}{2}\, \lambda\, m^{\ell/2}.
\label{eq:fluidMAGICell}
\end{align}
The equation-of-state parameter is therefore
\begin{align}
    w\eff \equiv\frac{p\eff}{\varepsilon\eff}=\frac{\ell}{2-\ell}.
    \label{eq:well}
\end{align}
This holds identically, regardless of the background, so the chronology fluid is barotropic for every $\ell$. It follows from Eq.~\eqref{sound_speed} that
\begin{align}
    c_s^2 = \frac{\ell}{2-\ell}.
    \label{eq:csell}
\end{align}
Consequently, $c_s^2 > 0$ only for $0 < \ell <2$. This is a necessary condition for a healthy model, and the original choice, $\ell=4$, violates it.

The other requirement for stability is
\begin{align}
\varepsilon\eff+p\eff=-\lambda m^{\ell/2}>0,
\label{eq:NECell}
\end{align}
so we need $\lambda<0$, the opposite of the sign we had in the original model. For $0<\ell<2$, this also gives a positive energy density. The potential issue here is that $\lambda$ is a Lagrange multiplier, a field that the equations determine dynamically rather than a parameter we choose; nothing so far keeps it from changing sign from one point to another. We address this point next.

\subsection{Transverse diffeomorphisms and the sign of the Lagrange multiplier}
\label{sec:constant}

Taking the divergence of Eq.~\eqref{eq:EinsteinMAGICell} and using the contracted Bianchi identity, we find that, on shell,
\begin{align}
\gnabla^\mu\Cc_{\mu\nu}=\gnabla^\mu T_{\mu\nu}.
\label{eq:divCT}
\end{align}
On the right-hand side of Eq.~\eqref{eq:divCT}, matter is invariant only under $\TDiff$, so its stress tensor need not be conserved. As we show in Appendix~\ref{app:tdiff}, following Ref.~\cite{MAGIC},
\begin{align}
\gnabla^\mu T_{\mu\nu}=\sqrt m\;\partial_\nu\psi_{\rm m},\qquad \psi_{\rm m}\equiv-2\sqrt\fm\,\frac{\delta S_{\rm m}}{\delta\fm}.
\label{eq:TDiffNoether}
\end{align}
The divergence of the matter stress tensor need not vanish, but it is constrained to be $\sqrt m$ times a gradient; the response of the matter action to the background density determines that gradient. Consistently, for $\fm$-blind matter, $\psi_{\rm m}=0$, and the stress tensor is conserved.

On the left-hand side of Eq.~\eqref{eq:divCT}, the chronology sector obeys an identity of the same form as Eq.~\eqref{eq:TDiffNoether}. This is to be expected, since it is built from the same background. To see this, apply $\gnabla^\mu$ to $\Cc_{\mu\nu}$ from Eq.~\eqref{eq:EinsteinMAGICell},
\begin{align}
    \gnabla^\mu \Cc_{\mu\nu} = \gnabla^\mu\left(\lambda\,\partial_\mu\phi\,\partial_\nu\phi\right) + \frac{\ell}{2}\,\gnabla^\mu \left( \lambda\, m^{\ell/2} \right) g_{\mu\nu}.
\end{align}
Using the product rule on the first term,
\begin{align}\label{4.14}
    \gnabla^\mu\big(\lambda\,\partial_\mu\phi\,\partial_\nu\phi\big) = \partial_\nu\phi\,\gnabla^\mu\big(\lambda\,\partial_\mu\phi\big)+\frac{\lambda}{2}\,\partial_\nu(\partial\phi)^2,
\end{align}
where, in the second term of Eq.~\eqref{4.14}, we used the symmetry $\gnabla_\mu\partial_\nu\phi =\gnabla_\nu\partial_\mu\phi$. The first term of Eq.~\eqref{4.14} vanishes by Eq.~\eqref{eq:phiEOM}, and, using the norm condition from Eq.~\eqref{eq:phinormMAGIC_ell}, we obtain
\begin{align}
\gnabla^\mu\big(\lambda\,\partial_\mu\phi\,\partial_\nu\phi\big) =-\frac{\lambda}{2}\,\partial_\nu m^{\ell/2}.
\end{align}
Hence,
\begin{align}
\gnabla^\mu\Cc_{\mu\nu} = -\frac{\lambda}{2}\,\partial_\nu m^{\ell/2} +\frac{\ell}{2}\,\partial_\nu\big(\lambda\, m^{\ell/2}\big).
\end{align}
This can be expressed equivalently as
\begin{align}
\gnabla^\mu\Cc_{\mu\nu} =\sqrt m\;\partial_\nu\psi_\ell, \qquad \psi_\ell\equiv\frac{\ell}{2}\,\lambda\, m^{(\ell-1)/2}.
\label{eq:psiell}
\end{align}
For $\ell=4$, this gives $\psi_4=2\lambda m^{3/2}$, which coincides with what we found in Ref.~\cite{MAGIC}.

Combining Eqs.~\eqref{eq:divCT},~\eqref{eq:TDiffNoether}, and~\eqref{eq:psiell}, we find that $\psi_\ell-\psi_{\rm m}$ is constant, which we parameterize by $\ell\lambda_0/2$ for convenience. Equations~\eqref{eq:TDiffNoether} and~\eqref{eq:psiell} then give
\begin{align}
\lambda\, m^{(\ell-1)/2}+\frac{4}{\ell}\sqrt\fm\,\frac{\delta S_{\rm m}}{\delta\fm}=\lambda_0,
\label{eq:consistency}
\end{align}
which, for $\ell=4$, is the consistency condition of Ref.~\cite{MAGIC}. The Lagrange multiplier is therefore not free after all,
\begin{align}
\lambda=m^{(1-\ell)/2}\left(\lambda_0+\frac{2}{\ell}\,\psi_{\rm m}\right).
\label{eq:lambdaTDiff}
\end{align}
Its spacetime dependence is determined by $m$ and by the response of matter to the background; only the integration constant $\lambda_0$ is left to the initial data. This is similar to unimodular gravity~\cite{HenneauxTeitelboim1989}. There, fixing the volume form takes away the trace of the Einstein equations, but the Bianchi identity gives it back, with the cosmological constant appearing as an integration constant. Here, the fixed density $\fm$ plays the role of the fixed volume form, and $\lambda_0$ that of the cosmological constant.

Had gravity kept the full diffeomorphism group, as in GR coupled to matter with broken diffeomorphisms, the Bianchi identity would force $\gnabla^\mu T_{\mu\nu}=0$, that is, a constant $\psi_{\rm m}$, which is an extra condition on the matter fields and the metric~\cite{JMM2024a}. In \MAGICl{\ell}, gravity and matter share the residual $\TDiff$ symmetry. Matter and the chronology sector exchange energy and momentum through the background, and only their total energy and momentum are conserved. For $\fm$-blind matter, there is no exchange between the two sectors. The chronology sector is conserved on its own, and Eq.~\eqref{eq:lambdaTDiff} reduces to
\begin{align}
\lambda=\lambda_0\, m^{(1-\ell)/2}.
\label{eq:lambda0}
\end{align}
The multiplier then has the sign of $\lambda_0$ everywhere.

\subsection{Stability}
\label{sec:stability}

Substituting Eq.~\eqref{eq:lambdaTDiff} into Eq.~\eqref{eq:NECell}, we obtain
\begin{align}
\varepsilon\eff+p\eff=-\sqrt m\left(\lambda_0+\frac{2}{\ell}\,\psi_{\rm m}\right).
\label{eq:enthalpyTDiff}
\end{align}
While Eq.~\eqref{eq:well} is an algebraic property of $\Cc_{\mu\nu}$ that holds whatever matter does, the energy and momentum that the fluid exchanges with matter make its perturbations depend on how matter responds to the background. It is therefore simplest to analyze the chronology sector first in isolation, i.e., for $\fm$-blind matter. In that case, substituting Eq.~\eqref{eq:lambda0} into Eq.~\eqref{eq:fluidMAGICell} gives
\begin{align}
\varepsilon\eff=\left(\frac{\ell}{2}-1\right)\lambda_0\sqrt m,\qquad p\eff=-\frac{\ell}{2}\,\lambda_0\sqrt m.
\label{eq:fluidlambda0}
\end{align}
Since the fluid is conserved and barotropic, the argument of Sec.~\ref{sec:anatomy} still applies as it stands. The compression energy and the kinetic energy of the flow in Eq.~\eqref{eq:waveenergy} are both positive, so that the scalar is neither a ghost nor gradient unstable, if and only if
\begin{align}
\lambda_0<0\qquad\text{and}\qquad 0<\ell<2.
\label{eq:window}
\end{align}
In this window, $\lambda_0<0$ is also what renders the energy density positive---at every point, not only on a background. Moreover, since $\lambda_0$ is a constant, a solution that starts on this branch never leaves it.

It is noteworthy here that, locally and on shell, the chronology sector is a purely kinetic k-essence~\cite{APMS2000,Scherrer2004}, with Lagrangian density $\sqg\,P(X)$, where $X\equiv-\frac12(\partial\phi)^2$ and
\begin{align}
P(X)=-\frac{\ell\lambda_0}{2}\,(2X)^{1/\ell}.
\label{eq:kessence}
\end{align}
With subscripts denoting derivatives with respect to $X$, its stress tensor, $P_X\,\partial_\mu\phi\,\partial_\nu\phi+P\,g_{\mu\nu}$ with $P_X=-\lambda$, is our $T^{\rm eff}_{\mu\nu}$. Similarly, its field equation is our Eq.~\eqref{eq:phiEOM}, and its squared sound speed, $c_s^2=P_X/(P_X+2XP_{XX})$~\cite{GarrigaMukhanov1999}, is our Eq.~\eqref{eq:csell}. This is not surprising; we already noted in Ref.~\cite{MAGIC} that \MAGIC{} is, locally and on shell, equivalent to GUMG. Since GUMG itself is dynamically equivalent to k-essence~\cite{BKV2021}, so must \MAGIC{} be. What \MAGIC{} adds here is the motivation for this Lagrangian and its \emph{geometric origin}.

As an independent check, the k-essence form also confirms the stability on FLRW, where the scalar mixes with gravity. Since the constant-$\phi$ slices are orthogonal to $u^\mu$, the perturbation $\chi$ is, up to sign, the comoving curvature perturbation. For any k-essence, the quadratic action of $\chi$ is Eq.~\eqref{eq:S2MAGIC}, with~\cite{GarrigaMukhanov1999}
\begin{align}
\mathcal Z^2c_s^2=\frac{a^2}{H^2}\left(\varepsilon\eff+p\eff\right),
\label{eq:Zkess}
\end{align}
where $H\equiv a'/a^2$ is the Hubble rate. On the matter-free, spatially flat branch with $\Lambda=0$, the Friedmann equation, $H^2=\varepsilon\eff/3$, and Eq.~\eqref{eq:well} give
\begin{align}
\mathcal Z^2=\frac{6a^2}{\ell},\qquad c_s^2=\frac{\ell}{2-\ell}.
\label{eq:Z2ell}
\end{align}
Hence, on this branch, which has $\varepsilon\eff>0$, the mode is never a ghost, and it is free of gradient instabilities exactly in the window of Eq.~\eqref{eq:window}.\footnote{The GUMG route works just as well. In unitary gauge and in spatial coordinates in which $\fm=1$, the norm condition, Eq.~\eqref{eq:phinormMAGIC_ell}, becomes the lapse constraint $N=h^{\ell/(4-2\ell)}$, for which the GUMG formulas of Refs.~\cite{BK2017,BKKN2019,BKV2021} return the same coefficients as in Eq.~\eqref{eq:Z2ell}.}

So far, we have assumed $\fm$-blind matter. Matter that couples to $\fm$ changes this picture only through $\psi_{\rm m}$. In Eq.~\eqref{eq:enthalpyTDiff}, it shifts $\lambda_0$ by $2\psi_{\rm m}/\ell$, and, through its dependence on the volume ratio and on the matter fields, it adds to the fluid equations a source that ties the time function to matter. Since the window in Eq.~\eqref{eq:window} is defined by strict inequalities, however, it survives couplings that are weak enough, i.e., couplings for which $\psi_{\rm m}$ and its response to the volume ratio, $m\,\partial\psi_{\rm m}/\partial m$, are small compared with $|\lambda_0|$. Strong couplings to $\fm$ are model dependent, and they can move the window in either direction.

Even though it lies outside the stable window, the limit $\ell \to \infty$ is worth considering. This case is the ``hard-wall'' limit from the viewpoint of effective field theory. Indeed, since $m^{\ell/2}=\exp[-\ell\ln(\sqg/\sqrt\fm)]$, the background term is an exponential in the logarithm of the volume ratio, and it becomes infinitely steep as $\ell\to\infty$. At any point where the metric volume $\sqg$ is larger than the background volume $\sqrt\fm$, i.e., where $m<1$, the effect is negligible. However, once $\sqg$ drops below $\sqrt\fm$, the potential diverges, leading to strong coupling and acting as a hard wall for the dynamics of the conformal part of the metric. As a result, \MAGICl{\infty} is very close to GR for all cases with $\sqg>\sqrt{\fm}$, although there the gradient of the time function becomes vanishingly small, since Eq.~\eqref{eq:phinormMAGIC_ell} gives $(\partial\phi)^2=-m^{\ell/2}\to0$. For $\fm$-blind matter, we define $\Lambda_\ell \equiv \ell \lambda_0 /2$, a quantity that we hold fixed as $\ell \to \infty$ so that the energy density remains finite. Hence, the stress tensor of the chronology sector becomes
\begin{align}
    T^{\rm eff}_{\mu\nu} = -\Lambda_\ell \sqrt m \left(g_{\mu\nu}+\frac{2}{\ell} \,u_\mu u_\nu\right). \label{eq:Tefflarge}
\end{align}
The term that depends on the time function is now suppressed by $1/\ell$. Also, $\sqrt{m}$ is not free; the norm condition, Eq.~\eqref{eq:phinormMAGIC_ell}, keeps $\partial_\mu \phi$ finite and nonzero only if $\sqrt{m} = 1 +\mathcal{O}(1/\ell)$.\footnote{This follows from rewriting Eq.~\eqref{eq:phinormMAGIC_ell} as $\sqrt{m} = \exp \Big(\frac{1}{\ell} \ln{\left(-(\partial \phi)^2\right)}\Big)$ and expanding the exponential in powers of $1/\ell$, with $-(\partial \phi)^2$ held finite and nonzero.} Thus, $\sqg \to\sqrt{\fm}$, which is again the unimodular-gravity condition. It follows that Eq.~\eqref{eq:EinsteinMAGICell} becomes
\begin{align}
    G_{\mu\nu}+(\Lambda+\Lambda_\ell)\,g_{\mu\nu}=T_{\mu\nu}, \qquad \ell \to \infty.
\end{align}
For large but finite $\ell$, the chronology sector therefore looks like dark energy with $1+w\eff=-2/(\ell-2)$, slightly on the phantom side of $-1$.

\subsection{Degenerate metrics}
\label{sec:degeneracy}

In this subsection, we verify that degenerate metrics remain suppressed after the modification. In Ref.~\cite{MAGIC}, we showed that the norm condition keeps the metric away from degeneracy, given an additional premise on the orientation of the metric volume. Here, we give a sharper argument that needs no such premise and works for every $\ell$. With $Q_\mu=2\partial_\mu\phi$, Eqs.~\eqref{covDer} and~\eqref{eq:Qtrace} give $\partial_\mu\ln\sqg=\Gamma^\nu{}_{\mu\nu}+\partial_\mu\phi$, so, along any curve $x^\mu(s)$ with tangent $v^\mu\equiv\dd x^\mu/\dd s$, this integrates to
\begin{align}
\sqrt{-g(s)}=\sqrt{-g(0)}\,\exp\!\left[\int_0^s v^\mu\Gamma^\nu{}_{\mu\nu}\,\dd s'+\phi(s)-\phi(0)\right].
\label{eq:orientation}
\end{align}
The metric volume therefore never changes sign, and, as long as the independent connection stays regular along the curve, so that $v^\mu\Gamma^\nu{}_{\mu\nu}$ is integrable, it can vanish only where $\phi\to-\infty$, in the infinite past of the time function. At the other end, Eq.~\eqref{eq:phinormMAGIC_ell} keeps $\partial_\mu\phi$ timelike wherever $m>0$, so the time function can lose its timelike gradient only where $m\to0$, that is, where the metric volume diverges relative to $\om$.

On shell, the integration constant of Sec.~\ref{sec:constant} makes the suppression stronger still, without any assumption on the connection. For $\fm$-blind matter, Eq.~\eqref{eq:fluidlambda0} shows that the energy density and the pressure of the chronology fluid are both proportional to $\lambda_0\sqrt m$ for every $\ell$. Since $\sqrt m=\sqrt\fm/\sqg$, this factor grows without bound in magnitude as the metric volume collapses at fixed $\om$, and the field equations connect this divergence to the curvature. To see that, we take the trace of Eq.~\eqref{eq:EinsteinMAGICell} and substitute it back, so that we can write the Ricci tensor as
\begin{align}
R_{\mu\nu} = \Lambda g_{\mu\nu} &+T_{\mu\nu}-\frac12\,T g_{\mu\nu} \notag\\
&-\lambda_0\sqrt m\left(u_\mu u_\nu-\frac{\ell-1}{2}\,g_{\mu\nu}\right),
\label{eq:Ricci}
\end{align}
where $T\equiv g^{\mu\nu}T_{\mu\nu}$. In the absence of matter and with $\Lambda=0$, this gives
\begin{align}
R_{\mu\nu}R^{\mu\nu}=\left(\ell^2-\ell+1\right)\lambda_0^2 \left(\frac{\sqrt{\fm}}{\sqg}\right)^2.
\label{eq:RicciSquared}
\end{align}
The coefficient $\ell^2-\ell+1$ is positive for every $\ell$, so this curvature invariant diverges as $\sqg\to0$ at fixed $\sqrt{\fm}$ whenever $\lambda_0\neq0$. (For $\lambda_0 =0$, the metric field equations reduce to those of GR.) If we reintroduce a cosmological constant and matter whose stress tensor has bounded components in the rest frame of $u^\mu$, they add only terms that grow at most like $\sqrt{\fm} /\sqg$, so the argument still holds. Also, allowing a weak coupling of matter to $\fm$ merely shifts $\lambda_0$ by $2\psi_{\rm m}/\ell$, as in Eq.~\eqref{eq:enthalpyTDiff}, so again it does not change the reasoning. Finally, because the projective shift is exact in our case, the independent connection has the same curvature as the Levi-Civita connection (Appendix~\ref{app:variation}), so any divergence appears in both. We therefore conclude that, on every branch where $\lambda_0 \neq0$, a metric degeneracy at fixed $\om$ is a curvature singularity.

Caustics of the flow of the time function also correspond to curvature singularities. With $\tau$ the proper time along $u^\mu$ and $\theta\equiv\gnabla_\mu u^\mu$ the expansion of the flow, conservation of the chronology fluid gives $\dd\varepsilon\eff/\dd\tau=-(\varepsilon\eff+p\eff)\,\theta$, so that $\varepsilon\eff =\varepsilon_{{\rm eff},0} \exp[-(1+w\eff)\int\theta\,\dd\tau]$. At a caustic, neighboring flow lines meet, the volume of a fluid element shrinks to zero, and $\int\theta\,\dd\tau\to-\infty$. Since $1+w\eff=2/(2-\ell)>0$ in the window of Eq.~\eqref{eq:window}, the exponent diverges. Therefore, $\varepsilon\eff$ diverges, and with it $m$. Since $\sqrt m$ also controls the curvature through Eq.~\eqref{eq:Ricci}, a caustic is a curvature singularity as well.

\section{\texorpdfstring{The choice $\ell=1$}{The choice l=1}}
\label{sec:ell1}

From the conceptual standpoint of causality preservation, $\ell$ is undetermined---it is an arbitrary choice of model.  It is only phenomenologically that the choice has significant implications.  Within the stable window, $c_s^2=\ell/(2-\ell)$ exceeds unity for $1<\ell<2$, so fluctuations of the time function would propagate faster than light, and the sound cone, rather than the light cone, would set the causal structure of the theory. On the other hand, for $0<\ell<1$, the fluctuations propagate inside the light cone. Only at $\ell=1$, where $c_s^2=1$, do the sound and light cones coincide, so that the theory has a single causal structure. For a theory that aims to achieve stable causality with as little deviation from GR as possible, we therefore choose $\ell=1$.

At $\ell=1$, the chronology sector simplifies considerably. The consistency condition, Eq.~\eqref{eq:consistency}, becomes
\begin{align}
\lambda+4\sqrt\fm\,\frac{\delta S_{\rm m}}{\delta\fm}=\lambda_0,
\end{align}
so, for $\fm$-blind matter, the multiplier is constant, and the time function obeys the wave equation,
\begin{align}
\lambda=\lambda_0,\qquad \gBox\phi=0.
\label{eq:ell1}
\end{align}
The norm condition becomes
\begin{align}
    (\partial\phi)^2=-\sqrt m,
\end{align}
so the stress tensor of the chronology sector is
\begin{align}
T^{\rm eff}_{\mu\nu}=-\lambda_0\left(\partial_\mu\phi\,\partial_\nu\phi-\frac12\,g_{\mu\nu}\,(\partial\phi)^2\right),
\end{align}
which is that of a free massless scalar field that has the canonical sign for $\lambda_0<0$. Since $\fm$-blind matter couples to the metric alone, this scalar interacts with matter only through gravity and mediates no fifth force. In the cosmological sector, it acts as a stiff fluid, with $\varepsilon\eff=p\eff=-\lambda_0\sqrt m/2$. In the absence of matter and with $\Lambda=0$, Eq.~\eqref{eq:Ricci} reduces to $R_{\mu\nu}=-\lambda_0\,\partial_\mu\phi\,\partial_\nu\phi$, so that $R_{\mu\nu}R^{\mu\nu}=\lambda_0^2\,[(\partial\phi)^2]^2$, and the curvature diverges together with the gradient of the time function when the metric degenerates.

\begin{table}[t]
\caption{The original model, \MAGICl{4}, and its stable version, \MAGICl{1}. The first two rows hold for any matter, and the others for $\fm$-blind matter, $\psi_{\rm m}=0$. The branch of \MAGICl{4} with positive energy density has $\lambda_0>0$, and the healthy branch of \MAGICl{1} has $\lambda_0<0$.}
\label{tab:comparison}
\begin{ruledtabular}
\begin{tabular}{lcc}
 & \MAGICl{4} & \MAGICl{1} \\
\hline
Norm condition & $(\partial\phi)^2=-m^2$ & $(\partial\phi)^2=-\sqrt m$ \\
$\lambda$ on shell & $m^{-3/2}\big(\lambda_0+\frac12\psi_{\rm m}\big)$ & $\lambda_0+2\psi_{\rm m}$ \\
$w\eff=c_s^2$ & $-2$ & $1$ \\
$\varepsilon\eff+p\eff$ & $-\lambda_0\sqrt m<0$ & $-\lambda_0\sqrt m>0$ \\
Energy conditions & all violated & all satisfied \\
Scalar mode & gradient unstable & stable, luminal \\
\end{tabular}
\end{ruledtabular}
\end{table}

We compare the new model to the original in Table~\ref{tab:comparison}. Everything that made \MAGIC{} a chronology-protecting theory carries over unchanged, since none of it depends on $\ell$. The projective symmetry is broken in the same way, $Q_\mu$ is still timelike and closed, the connection is still given by Eq.~\eqref{eq:Gammasol}, the Gauss law still holds, and when $Q_\mu$ is exact, $\phi$ is still a global time function and the spacetime is stably causal. The residual symmetry is still $\TDiff$, shared by gravity and matter, with the consistency condition, Eq.~\eqref{eq:consistency}, in place of that of Ref.~\cite{MAGIC}. Degenerate metrics are still suppressed, and, as shown in Sec.~\ref{sec:degeneracy}, a degeneracy at fixed $\om$ is a curvature singularity whenever $\lambda_0\neq0$. On FLRW, the spectrum still consists of the two tensor modes of GR and a single scalar. What changes are the signs of $\varepsilon\eff+p\eff$ and of $c_s^2$. With that minimal change, the chronology sector goes from violating the null energy condition to satisfying all the standard energy conditions. It thus no longer provides the violation that a time machine with a compactly generated Cauchy horizon requires~\cite{Hawking1992}, while stable causality still follows dynamically.

\section{Conclusion}
\label{sec:conclusion}

We have shown that the gradient instability of \MAGIC{} is an artifact of an unnecessary choice that makes the chronology sector a fluid that violates the null energy condition. In the generalization to \MAGICl{\ell}, the geometric construction remains the same. The chronology sector behaves as a barotropic perfect fluid with $w\eff=c_s^2=\ell/(2-\ell)$, which, for $\fm$-blind matter, has neither ghosts nor gradient instabilities when $\lambda_0<0$ and $0<\ell<2$, a window that survives weak couplings to $\fm$. Since $\lambda_0$ is a constant, a solution on this branch stays on it, with a positive energy density at every point. Motivated by minimal deviation from GR, we require the sound cone to coincide with the metric light cone; this picks out $\ell=1$, for which the time function is a free massless scalar field and the chronology sector satisfies all the standard energy conditions. Stable causality---with both its requirements, the time function and metric non-degeneracy---carries over from the original model. We have also sharpened the non-degeneracy argument by showing that a degeneracy of the metric at fixed background volume corresponds to a curvature singularity whenever $\lambda_0\neq0$, and so does any caustic of the flow of the time function.

As in the original model, $\phi$ is a global time function only when $Q_\mu$ is globally exact, which we have assumed rather than derived. Obtaining this global exactness dynamically from the action itself is left for future work.

\begin{acknowledgments}
We are grateful to the anonymous referee of our earlier work, Ref.~\cite{MAGIC}, whose comments on the phenomenology of the original model led us to revisit this question more carefully. We also acknowledge using Claude (Anthropic) solely to proofread the manuscript for grammar and typographical errors; all content is otherwise our own.
\end{acknowledgments}

\appendix

\section{Variation with respect to the metric}
\label{app:variation}

We use two variations repeatedly. The first is Jacobi's formula for the variation of the determinant of an invertible matrix $A$, namely, $\delta\ln\det A=\mathrm{tr}(A^{-1}\delta A)$. Applied to the metric, together with $g^{\mu\nu}\delta g_{\mu\nu}=-g_{\mu\nu}\delta g^{\mu\nu}$, which follows from varying $g^{\mu\alpha}g_{\alpha\nu}=\delta^\mu_\nu$, it gives
\begin{align}
\delta g=-g\,g_{\mu\nu}\,\delta g^{\mu\nu}.
\label{eq:Jacobi}
\end{align}
Since $\fm$ is fixed and $m=\fm/(-g)$,
\begin{align}
    \delta m = -m \,\frac{\delta g}{g} =m\, g_{\mu\nu}\,\delta g^{\mu\nu},
\end{align}
and $\delta m^{\ell/2}=\frac{\ell}{2}\,m^{\ell/2-1}\,\delta m$ then gives Eq.~\eqref{eq:deltam}.

The second is the variation of the non-metricity trace at fixed connection. By Eqs.~\eqref{covDer} and~\eqref{eq:Qtrace}, with $\sqg$ a density of weight one, we have $Q_\nu =2\,\partial_\nu\ln\sqg-2\,\Gamma^\sigma{}_{\nu\sigma}$. Only the first term varies, and Eq.~\eqref{eq:Jacobi} gives
\begin{align}
\delta Q_\nu=2\,\partial_\nu\!\left(\frac{\delta\sqg}{\sqg}\right)=-\partial_\nu\big(g_{\alpha\beta}\,\delta g^{\alpha\beta}\big).
\label{eq:deltaQ}
\end{align}

We now vary the action of the chronology sector,
\begin{align}
S_{\rm chron}\equiv\frac12\int\dd^4x\,\sqg\,\lambda\,\mathcal C_\ell+\frac12\int\dd^4x\,\sqg\,\xi^{[\mu\nu]}R'_{\mu\nu}.
\end{align}
The homothetic curvature depends only on the connection, so the second term varies only through $\sqg$, which multiplies $R'_{\mu\nu}=0$ on shell. In the first term, the variation of $\sqg$ likewise multiplies $\mathcal C_\ell=0$. Thus,
\begin{align}
\delta S_{\rm chron}=\frac12\int\dd^4x\,\sqg\,\lambda\,\delta\mathcal C_\ell .
\label{eq:A1}
\end{align}
The first term of $\mathcal C_\ell$ in Eq.~\eqref{eq:family_Q} varies through the inverse metric and through $Q_\mu$, and the second through $m$, so
\begin{align}
\delta\mathcal C_\ell&=\frac14\,Q_\mu Q_\nu\,\delta g^{\mu\nu}+\frac12\,Q^\nu\,\delta Q_\nu+\frac{\ell}{2}\,m^{\ell/2}g_{\mu\nu}\,\delta g^{\mu\nu}.
\end{align}
With Eq.~\eqref{eq:deltaQ}, this becomes
\begin{align}
\delta\mathcal C_\ell=E_{\mu\nu}\,\delta g^{\mu\nu}-\frac12\,Q^\nu\,\partial_\nu\big(g_{\alpha\beta}\,\delta g^{\alpha\beta}\big),
\end{align}
where $E_{\mu\nu}\equiv\frac14\,Q_\mu Q_\nu+\frac{\ell}{2}\,m^{\ell/2}g_{\mu\nu}$. Substituting this into Eq.~\eqref{eq:A1} and integrating the derivative term by parts, we drop the vanishing boundary term and find
\begin{align}
\delta S_{\rm chron}&=\frac12\int\dd^4x\,\sqg\,\lambda\,E_{\mu\nu}\,\delta g^{\mu\nu}\notag\\
&\quad+\frac14\int\dd^4x\;\partial_\alpha\big(\lambda\sqg\,Q^\alpha\big)\,g_{\mu\nu}\,\delta g^{\mu\nu}.
\end{align}
Since $Q^\alpha=2\partial^\alpha\phi$, the second integrand is proportional to $\partial_\alpha\big(\lambda\sqg\,\partial^\alpha\phi\big)$, which vanishes by the equation of motion, Eq.~\eqref{eq:phiEOM}. In the first integrand, $Q^\alpha=2\partial^\alpha\phi$ again gives
\begin{align}
\lambda E_{\mu\nu}=\lambda\,\partial_\mu\phi\,\partial_\nu\phi+\frac{\ell}{2}\,\lambda\, m^{\ell/2}g_{\mu\nu}=\Cc_{\mu\nu},
\end{align}
and we arrive at
\begin{align}
\frac{\delta S_{\rm chron}}{\delta g^{\mu\nu}} =\frac{\sqg}{2}\,\Cc_{\mu\nu}.
\label{eq:dSchron}
\end{align}

Finally, the remaining terms of the action vary as in the Palatini formulation of GR~\cite{MAGIC},
\begin{align}\label{A15}
&\frac{\delta}{\delta g^{\mu\nu}}\left[\frac12\int\dd^4x\,\sqg \Big(g^{\alpha\beta}R_{\alpha\beta}[\boldsymbol\Gamma] -2\Lambda\Big) +S_{\rm m}[\mathbf g,\Psi;\fm]\right]\notag\\
&\qquad=\frac{\sqg}{2}\left(G_{(\mu\nu)}[\boldsymbol\Gamma] +\Lambda g_{\mu\nu} -T_{\mu\nu}\right),
\end{align}
where $G_{(\mu\nu)}[\boldsymbol\Gamma] \equiv R_{(\mu\nu)}[\boldsymbol\Gamma]-\frac12 R[\mathbf g,\boldsymbol\Gamma]\,g_{\mu\nu}$ is the Einstein tensor built from the metric and the independent connection. To evaluate it on the connection solution, Eq.~\eqref{eq:Gammasol}, note the following. Under a projective transformation of the form $\Gamma^\rho{}_{\mu\nu}\to\Gamma^\rho{}_{\mu\nu}+\delta^\rho_\nu A_\mu$, the Riemann tensor transforms as
\begin{align}
R^\rho{}_{\sigma\mu\nu}[\boldsymbol\Gamma]\to R^\rho{}_{\sigma\mu\nu}[\boldsymbol\Gamma]+2\,\delta^\rho_\sigma\,\partial_{[\mu}A_{\nu]}.
\end{align}
For $A_\mu=-\frac14\partial_\mu\phi$, the last term vanishes. The curvature of the connection in Eq.~\eqref{eq:Gammasol} is therefore the same as that of the Levi-Civita connection, and so is the Einstein tensor. Adding Eq.~\eqref{eq:dSchron} to Eq.~\eqref{A15} and setting the total variation to zero gives Eq.~\eqref{eq:EinsteinMAGICell}.

\section{TDiff identities}
\label{app:tdiff}

Under an infinitesimal diffeomorphism generated by $\zeta^\mu$, the inverse metric and a scalar density $\mathfrak S$ of weight $n$ change by their Lie derivatives,
\begin{align}
\Lie_\zeta g^{\mu\nu}&=-\left(\gnabla^\mu\zeta^\nu+\gnabla^\nu\zeta^\mu\right),\\
\Lie_\zeta\mathfrak S&=\zeta^\rho\,\partial_\rho\mathfrak S+n\,\mathfrak S\,\partial_\rho\zeta^\rho .\label{TDiff_density}
\end{align}
For the background density, $n=2$, and Eq.~\eqref{TDiff_density} gives Eq.~\eqref{eq:TDiff}, since $\zeta^\rho\partial_\rho\fm+2\fm\,\partial_\rho\zeta^\rho=2\sqrt\fm\,\partial_\rho(\sqrt\fm\,\zeta^\rho)$. The diffeomorphisms that leave $\fm$ invariant are thus those for which $\sqrt\fm\,\zeta^\mu$ is divergence free---they form $\TDiff$.

Consider now a sector $S_i[\mathbf g,\Phi_i;\fm]$ of the action, built from the metric, its own matter fields $\Phi_i$, and $\fm$, with its stress tensor $T^{(i)}_{\mu\nu}$ defined as in Eq.~\eqref{eq:Tdef}. Such an action is covariant in the passive sense~\cite{MAGIC}, that is, it is invariant under any diffeomorphism that acts on all of its arguments, $\fm$ included. On the shell of $\Phi_i$, only the variations of the metric and of $\fm$ survive, so
\begin{align}
0=\int\dd^4x\,\frac{\delta S_i}{\delta g^{\mu\nu}}\,\Lie_\zeta g^{\mu\nu}+\int\dd^4x\,\frac{\delta S_i}{\delta\fm}\,\Lie_\zeta\fm .
\label{eq:B10}
\end{align}
In the first integral, we use the symmetry of $T^{(i)}_{\mu\nu}$ and integrate by parts,
\begin{align}
\int\dd^4x\,\frac{\delta S_i}{\delta g^{\mu\nu}}\,\Lie_\zeta g^{\mu\nu}&=\int\dd^4x\,\sqg\,T^{(i)}_{\mu\nu}\,\gnabla^\mu\zeta^\nu\notag\\
&=-\int\dd^4x\,\sqg\,\zeta^\nu\,\gnabla^\mu T^{(i)}_{\mu\nu},
\label{eq:B1}
\end{align}
and in the second, Eq.~\eqref{eq:TDiff} and an integration by parts give
\begin{align}
&\int\dd^4x\,\frac{\delta S_i}{\delta\fm}\,2\sqrt\fm\,\partial_\rho\big(\sqrt\fm\,\zeta^\rho\big)\notag\\
&\qquad=-2\int\dd^4x\,\sqrt\fm\,\zeta^\rho\,\partial_\rho\!\left(\sqrt\fm\,\frac{\delta S_i}{\delta\fm}\right).
\end{align}

Since $\zeta^\mu$ is arbitrary, equating the integrands and dividing by $\sqg$, we obtain
\begin{align}
\gnabla^\mu T^{(i)}_{\mu\nu}=\sqrt m\;\partial_\nu\psi_i,\qquad \psi_i\equiv-2\sqrt\fm\,\frac{\delta S_i}{\delta\fm}.
\label{eq:B2}
\end{align}
For matter, this is Eq.~\eqref{eq:TDiffNoether}. For an $\fm$-blind sector, $\psi_i=0$, and the stress tensor is conserved.

\bibliography{ref}

\end{document}